# 1.88-m Kottamia Telescope in Time-Domain Astronomy: Opportunities and Challenges

A.M. Abdelaziz, M. Ismail, Farag Elnagahy and Yosry A. Azzam
National Research Institute of Astronomy and Geophysics (NRIAG), Helwan, Cairo,11421, Egypt

*Corresponding author: A.M. Abdelaziz
Email: ahmed_astro84@nriag.sci.eg

Abstract. The 1.88-m Kottamia Telescope has been upgraded with a Zerodur optical system, modern CCD detectors, and the Kottamia Faint Imaging Spectro-Polarimeter (KFISP) instrument, repositioning it for time-domain astrophysics. We critically assess its capabilities via two case studies: high-cadence asteroid photometry yielding robust rotation periods, and exoplanet monitoring of Kepler-76b demonstrating precise transit-timing measurements. The telescope offers substantial advantages, including a large collecting area, a strategic longitude bridging observational gaps across continents, and versatile focal-plane instrumentation. However, persistent pointing and tracking instability, limited observing nights, and insufficient rapid-response software hinder transient follow-up. Despite these challenges, our findings confirm Kottamia is a competitive asset, proving proficient in small-body characterization and exoplanet photometry. We outline a strategic roadmap to address these limitations, ensuring enhanced scientific output in the era of all-sky synoptic surveys.

## 1. Introduction

Time-domain astronomy has emerged as one of the most dynamic and rapidly evolving fields in modern astrophysics, driven by the advent of all-sky synoptic surveys such as the Zwicky Transient Facility (ZTF), the Asteroid Terrestrial-impact Last Alert System (ATLAS), and the upcoming Vera C. Rubin Observatory's Legacy Survey of Space and Time (LSST). These facilities are discovering transient and variable phenomena at unprecedented rates, including supernovae, gamma-ray bursts, tidal disruption events, near-Earth asteroids, and exoplanetary transits. However, the sheer volume of discoveries generated by these surveys far exceeds the follow-up capacity of the largest 8–10 m class telescopes, creating a critical niche for intermediate-sized (1–3 m) facilities equipped with modern instrumentation.

These telescopes play an indispensable role in providing rapid-response photometric and spectroscopic characterization of newly discovered transients, refining orbits of near-Earth objects (NEOs), and conducting precise transit timing measurements of known exoplanetary systems. The 1.88-m Kottamia Telescope at the Kottamia Astronomical Observatory (KAO) in Egypt represents the largest optical reflecting facility in the Middle East and North Africa. Originally commissioned in 1963, the telescope has undergone a series of significant modernization efforts over the past two decades, including the replacement of its primary mirror with a high-quality Zerodur optical system by Zeiss in 2003, automation of its control system in 2008, and, most recently, the development of the Kottamia Faint Imaging Spectro-Polarimeter (KFISP), a versatile multi-modal instrument integrating direct imaging, spectroscopy, imaging polarimetry, and Spectro-polarimetry into a single unified system. KFISP expands the telescope's unvignetted field of view to approximately \(8 \times 8\) arcminutes, delivers a high optical throughput across the 350–900 nm wavelength range, and provides exceptional thermal and mechanical stability through a rigid carbon-fibre truss structure. The instrument employs a back-illuminated 2048 × 2048 E2V CCD detector cooled cryogenically to -110°C, ensuring exceptionally low thermal noise for deep photometric observations. These instrumental upgrades have repositioned the Kottamia Telescope as a competitive asset for a wide range of time-domain astrophysical studies.

In this paper, we present two dedicated observational case studies that demonstrate the current capabilities of the 1.88-m Kottamia Telescope for time-domain astronomy. The first case study focuses on the physical characterization of three near-Earth asteroids (3200) Phaethon, (29168) 1990 KJ, and (417264) 2006 AT2 using high-cadence photometric light curves. For each object, we derive robust rotation periods via the Lomb–Scargle periodogram method and present folded light curves and period spectra. The second case study reports on a photometric transit observation of the hot Jupiter Kepler-76b, demonstrating the telescope's viability for conducting precise follow-up characterization and transit-timing measurements of known exoplanetary systems. Beyond the scientific results, we provide a critical assessment of the telescope's operational constraints, including pointing and tracking stability issues, the limited number of accessible observing nights, and the need for further detector and software developments to enable rapid-response triggering for transient follow-up. Statistical analyses of our observation logs are presented to evaluate the telescope's performance in terms of photometric precision, detection efficiency, and cadence reliability across varying target magnitudes and sky conditions. By identifying both the opportunities and persistent challenges associated with the Kottamia Telescope, we aim to provide a strategic roadmap for overcoming its current limitations and maximizing its scientific output in the era of all-sky synoptic surveys.

This paper is structured as follows. In Section 2, we describe the 1.88-m Kottamia Telescope and its recent instrumental upgrades, including the KFISP instrument. Section 3 presents our two observational case studies: the physical properties of three near-Earth asteroids (Section 3.1) and the transit photometry and timing analysis of Kepler-76b (Section 3.2). Finally, Section 4 provides our conclusions and outlines future directions for the facility.

## 2. The 1.88-meter telescope at the Kottamia Astronomical Observatory (KAO)

The 1.88-meter telescope at the Kottamia Astronomical Observatory (KAO) in Egypt is situated at an altitude of 476 meters with an average seeing condition of 2 arcseconds. It was established in 1963 by NRIAG at latitude $29^\circ 55' 35.24''$ N and longitude $31^\circ 49' 45.85''$ E. The facility features a conventional reflector design mounted on an English-type structure supported by north and south piers. Its optical architecture centres on a 74-inch paraboloidal primary mirror with a focal ratio of F/4.9, complemented by interchangeable secondary optics. These secondary mirrors enable Newtonian configurations, a Cassegrain focus yielding an F/18 focal ratio with a plate scale of 6.1 arcsec/mm, and a Coudé focus achieving an F/28.9 focal ratio through specialized secondary and flat mirrors (Osman 2001). It includes an 18-meter observatory dome with an insulated, aluminium-painted galvanised steel shell, which maintains a minimal diurnal temperature variation of 3°C while housing the telescope. Mechanically supported by 26 travelling wheels and 15 guide rollers, the dome is driven by six three-phase motors to rotate once every six minutes. It features an upper “up and over” shutter and a bipartite lower lateral shutter, both complemented by a canvas windscreen to protect the 5-meter-wide aperture that extends beyond the zenith. To overcome some limitations with its Newtonian and Cassegrain stations, such as a narrow field of view and the inconvenience of mounting, the multi-purpose Faint Imaging Spectro-Polarimeter (KFISP) instrument was developed to create an effective f/6 telescope. KFISP is an advanced, multi-functional astronomical instrument designed for the 1.88-meter telescope. By integrating direct imaging, spectroscopy, imaging polarimetry, and Spectro-polarimetry into a single unified system, KFISP significantly expands the observatory’s observational capabilities and successfully mitigates the narrow field-of-view and instrumental constraints previously associated with the Cassegrain focus. This instrumentation milestone follows a series of infrastructural and optical modernizations at KAO, including the 2003 primary mirror upgrade by Zeiss and the 2008 control system automation, collectively advancing the facility toward contemporary standards of astronomical research (Azzam et al. 2022). The primary objective of the KFISP project is to establish a versatile observational facility capable of executing diverse astrophysical techniques without the necessity for frequent instrument exchanges. To achieve this, the instrument is engineered to expand the telescope’s field of view, enhance optical throughput, and deliver superior image quality through a rigid opto-mechanical architecture characterized by exceptional thermal and mechanical stability. Furthermore, KFISP integrates a comprehensive calibration system and supports four core observing modes: direct imaging, low- and medium-resolution spectroscopy, imaging polarimetry, and Spectro-polarimetry. KFISP features an entirely refractive optical architecture designed to eliminate internal reflective surfaces and thereby suppress instrumental polarization. The system comprises five distinct subsystems: the corrector section, which utilizes three spherical lenses acting as a focal reducer to expand the unvignetted field of view to approximately eight by eight arcminutes while preserving image quality; the collimator section, consisting of five lenses with a focal length of roughly 305 mm that transforms the incoming converging beam into a collimated beam optimized for subsequent filtering, dispersive, and polarimetric optics; the camera section, encompassing five optical elements that yield an effective focal ratio of f/6.14 to double the telescope’s field of view while maintaining high spatial resolution via a 2048 x 2048 CCD detector featuring 13.5 micro meter pixels; the parallel beam section, which accommodates dual filter wheels, grisms, half- and quarter-wave plates, and a Wollaston prism to facilitate rapid transitions among imaging, spectroscopic, and polarimetric modes; and an integrated calibration unit comprising a tungsten-halogen-illuminated integrating sphere for flat-fielding and a Thorium-Argon (Th-Ar) spectral lamp for precise wavelength calibration. Comprehensive optical simulations confirm the robust performance of the KFISP architecture, demonstrating high optical transmission across the 350-900 nm wavelength range, facilitated by specialized anti-reflection coatings applied to all optical surfaces. The design yields exceptional spot diagrams and concentrates more than 80 % of the encircled energy within the specified image radius across the entire field of view, thereby ensuring superior image quality across imaging, spectroscopic, and polarimetric configurations. Furthermore, the spectroscopic subsystems incorporate high-efficiency grisms optimized for both the blue and red spectral regions, enabling versatile low- and medium-resolution observations. KFISP is constructed using a double-layer carbon-fiber truss structure that provides exceptional structural rigidity while minimizing mass, yielding a total length of approximately 1.34 m and a weight of roughly 275 kg. The modular mechanical architecture facilitates streamlined maintenance and subsystem replacement while rigorously mitigating differential flexure among optical components. The instrument incorporates several major subsystems, including a calibration module, a corrector assembly, a guider and slit selector, a slit-viewing camera, a collimator focusing module, dual filter wheels, a grism wheel, a polarimeter module, and a primary scientific CCD camera. Detection is executed by a back-illuminated 2048 x 2048 E2V charge-coupled device cooled cryogenically with liquid nitrogen to approximately -110 °C, ensuring exceptionally low thermal noise during deep astronomical observations. Following comprehensive laboratory testing and subsequent integration onto the telescope, KFISP successfully achieved its first light milestones. The initial observational campaign encompassed direct imaging of the open cluster M39 and the starburst galaxy M82 (Cigar Galaxy), spectroscopic observations of M82, polarimetric measurements of polarized standard stars, and Spectro-polarimetric validations utilizing unpolarized standard stars. These inaugural results empirically confirmed that KFISP operates seamlessly across all intended configurations, fully satisfying its rigorous optical and mechanical design specifications. KFISP substantially advances the operational capabilities of the Kottamia Telescope by expanding the Cassegrain field of view from 2.8 to 8.2 arcminutes and consolidating four distinct observing modes into a single, cohesive instrument.

Furthermore, the integration of a comprehensive internal calibration system, enhanced optical efficiency, and a highly stable carbon-fiber opto-mechanical structure ensures exceptional performance, as empirically validated during commissioning and first-light observations. Collectively, these technological enhancements significantly broaden the observatory’s scientific utility, establishing a robust foundation for contemporary astrophysical research programs.

In conclusion, KFISP marks a transformative milestone in the instrumental evolution of the Kottamia Astronomical Observatory. By synthesizing imaging, spectroscopy, polarimetry, and Spectro-polarimetry within a unified, compact architecture, KFISP markedly elevates the scientific throughput and versatility of the 1.88-meter telescope. The convergence of an optimized optical prescription, exceptional structural stability, a dedicated internal calibration subsystem, and robust commissioning verification underscores its complete readiness for frontier observational programs. Consequently, KFISP is poised to catalyze advanced investigations into faint celestial sources, galactic morphology, stellar evolution, and polarimetric phenomena, thereby cementing the observatory’s status as a preeminent regional hub for contemporary astrophysical research (Azzam et al. 2022).

## 3. Case studies

### 3.1 Physical properties of 3 near-Earth asteroids

We carried out photometric observations of three near-Earth asteroids (NEAs), (3200) Phaethon, (29168), and (417264), using the 1.88-m Kottamia telescope (Egypt) equipped with a CCD camera and an R-band filter. The observations were reduced via standard differential photometry, and the instrumental magnitudes were corrected for airmass and normalized to unit heliocentric and geocentric distances. Owing to the limited number of observing nights and the short visibility windows of these objects, we were unable to construct full light curves covering complete rotation cycles. Nevertheless, the available data allowed us to search for periodic brightness variations using the Lomb–Scargle (L–S) periodogram (VanderPlas 2018), as implemented in the ASTROPY package (Astropy Collaboration et al. 2022). For each asteroid, we folded the differential photometry over a grid of trial periods and computed the root-mean-square (RMS) or root-mean-square error (RMSE) of the residuals about a Fourier-series model; the best rotation period is identified by the minimum of the resulting periodogram.

### 3.1.1 (3200) Phaethon

(3200) Phaethon, provisionally designated 1983 TB, was discovered on 11 October 1983 by Simon F. Green and John K. Davies from data returned by the IRAS satellite. It was the first asteroid to be discovered using images from a spacecraft. The asteroid received its permanent number and name in 1985, after Phaethon, the son of the sun god Helios in Greek mythology. Phaethon is an Apollo-type NEA with a highly eccentric orbit ($e = 0.8898$) that brings it closer to the Sun ($q = 0.14$ AU) than any other named asteroid. Its semimajor axis is 1.271 AU with an inclination of $22.26^\circ$. The asteroid is classified as a potentially hazardous asteroid (PHA) with an Earth MOID of 0.01955 AU. Phaethon is notable as the parent body of the Geminid meteor shower, which peaks annually in mid-December. The physical characteristics of Phaethon have been extensively studied. Radar observations from the 2017 apparition confirmed a rotation period of 3.6 hours and revealed that the asteroid is larger than previously thought, with an equatorial diameter exceeding 6 km. The mean diameter is estimated at $5.4 \pm 0.1$ km (volume-equivalent) to 6.25 km. The geometric albedo is 0.107. Spectroscopically, Phaethon is classified as a B/F-type asteroid, with mean colors of $B - V = 0.702 \pm 0.004$, $V - R = 0.309 \pm 0.003$, and $R - I = 0.266 \pm 0.004$. The sidereal rotation period is 3.603957 h, and recent studies have detected a spin-up of $2.1 \times 10^{-6}$ deg $day^{-2}$, corresponding to a period decrease of about 4 milliseconds per year. The asteroid has a top-shaped morphology with an equatorial ridge, resembling the shapes of Bennu and Ryugu (Taylor et al. 2019). Figure 1 and Figure 2 present our folded light curve and the corresponding period spectrum for Phaethon. The light curve shows a coherent modulation with a moderate amplitude, while the period spectrum exhibits a monotonic decrease in RMS from 3.50 to 3.70 h, reaching a minimum of $4.801 \times 10^{-2}$ mag at $3.601940 \pm 0.001557$ h. This result is in excellent agreement with the literature value of $\sim 3.603957$ h.

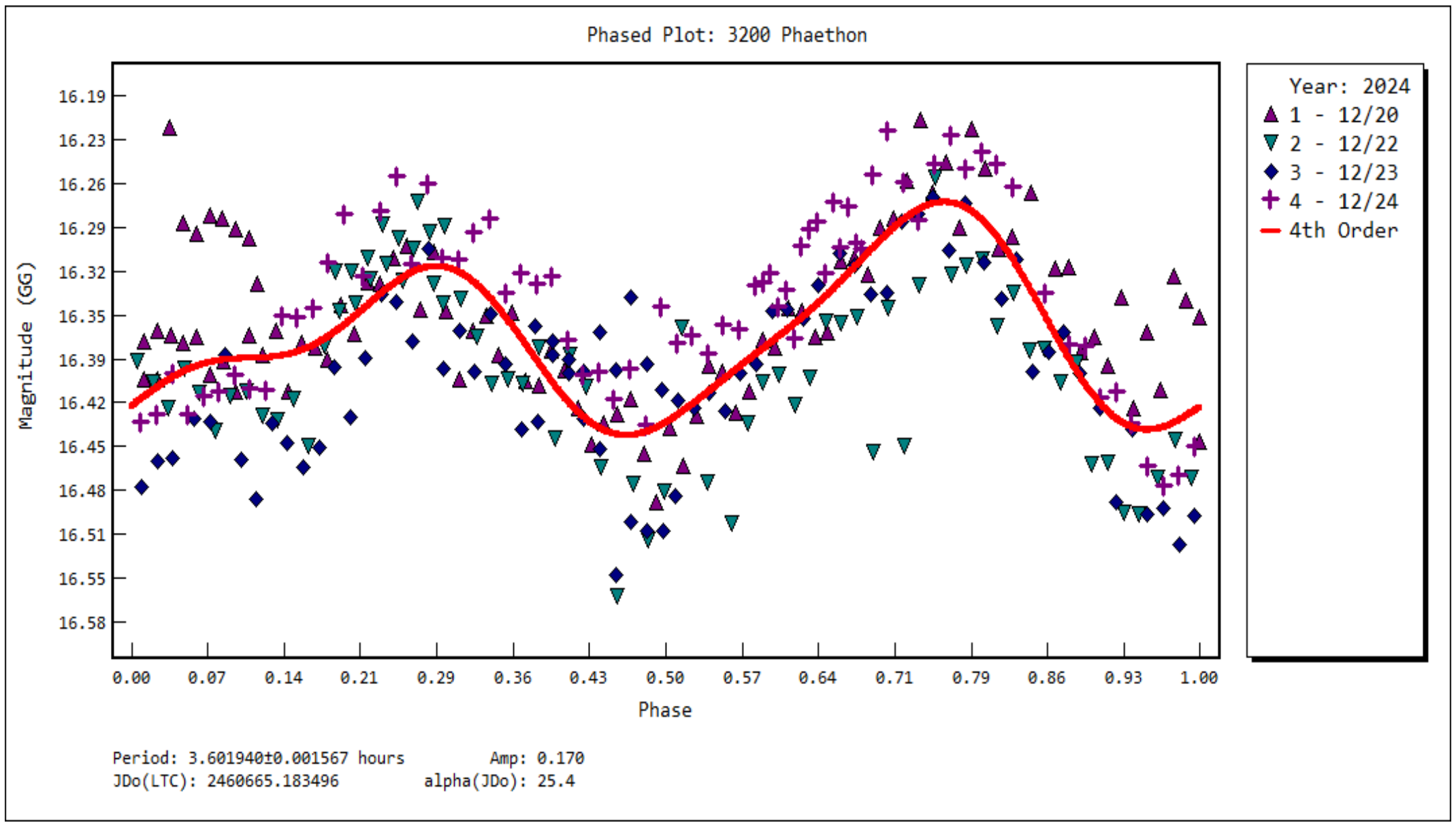

**Figure 1: The light curve of 3200 Phaethon**

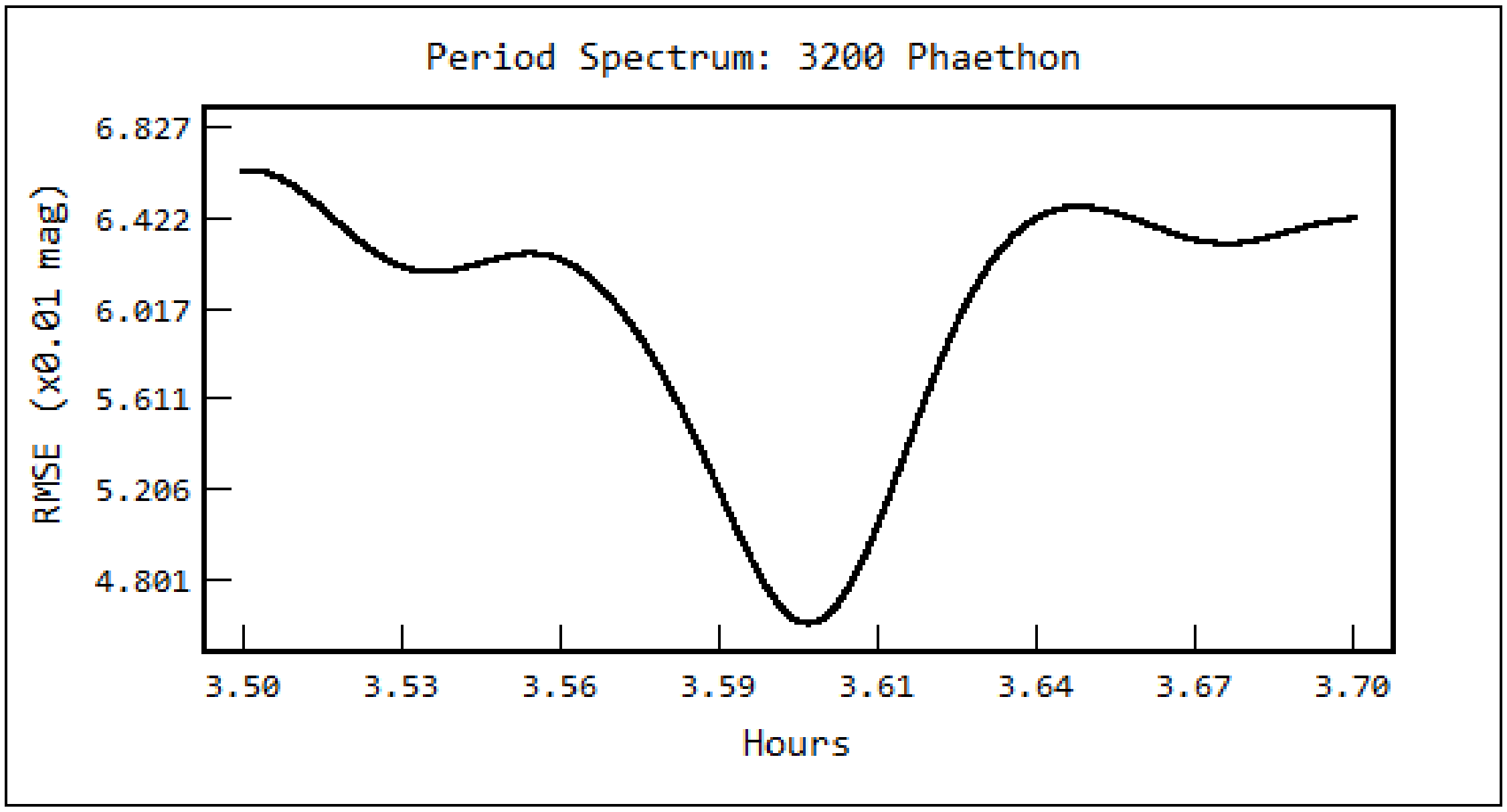

**Figure 2: The corresponding period spectrum for 3200 Phaethon**

### 3.1.2 (29168) 1990 KJ

(29168) 1990 KJ was discovered on 20 May 1990 by Eleanor F. Helin at Palomar Observatory, California. The asteroid received its permanent number on 2 October 2001 and carries the alternate designation 2000 CC114. (29168) is a main-belt asteroid with orbital elements including a semimajor axis of 2.308 AU, eccentricity of 0.1779, and inclination of $24.22^\circ$. The orbital period is 3.507 years (1280.97 days). The Earth MOID is 0.881 AU. The absolute magnitude is $H = 13.4$. The physical properties of (29168) are relatively well constrained. The effective diameter is $4.93 \pm 0.34$ km with a geometric albedo of $0.348 \pm 0.06$. This high albedo is characteristic of an S-type asteroid. The rotation period is $2.58247 \pm 0.00003$ h with a light curve amplitude of 0.14 mag. Notably, (29168) is a binary asteroid: a satellite was discovered on 30 April 2011 by P. Pravec and collaborators using light curve observations from Ondˇrejov Observatory and Kharkiv. The satellite orbits at a separation of approximately 13 km with an orbital period of $1.486 \pm 0.0008$ days. The secondary has a diameter $> 1.83$ km (Johnston 2024). Figure 3 displays our results for (29168). The folded light curve shows a clear, double-peaked modulation consistent with a binary system or an elongated primary. The period spectrum yields a best period of $2.582183 \pm 0.003830$ h, which is in excellent agreement with the literature value of 2.58247 h. The RMSE minimum of $7.885 \times 10^{-2}$ mag corresponds to a Light curve amplitude consistent with the reported value of 0.14 mag.

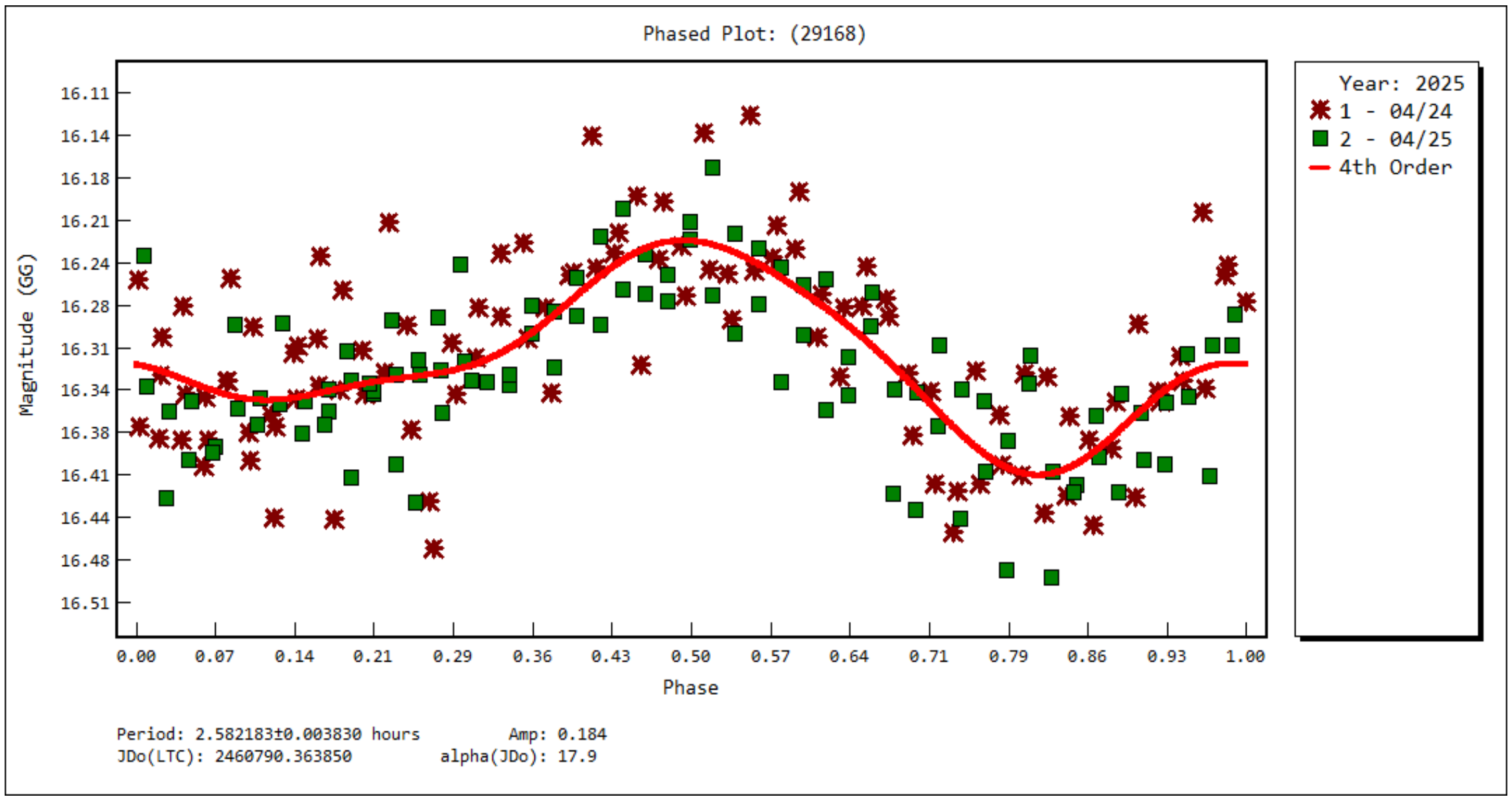

**Figure 3: The light curve of 29168**

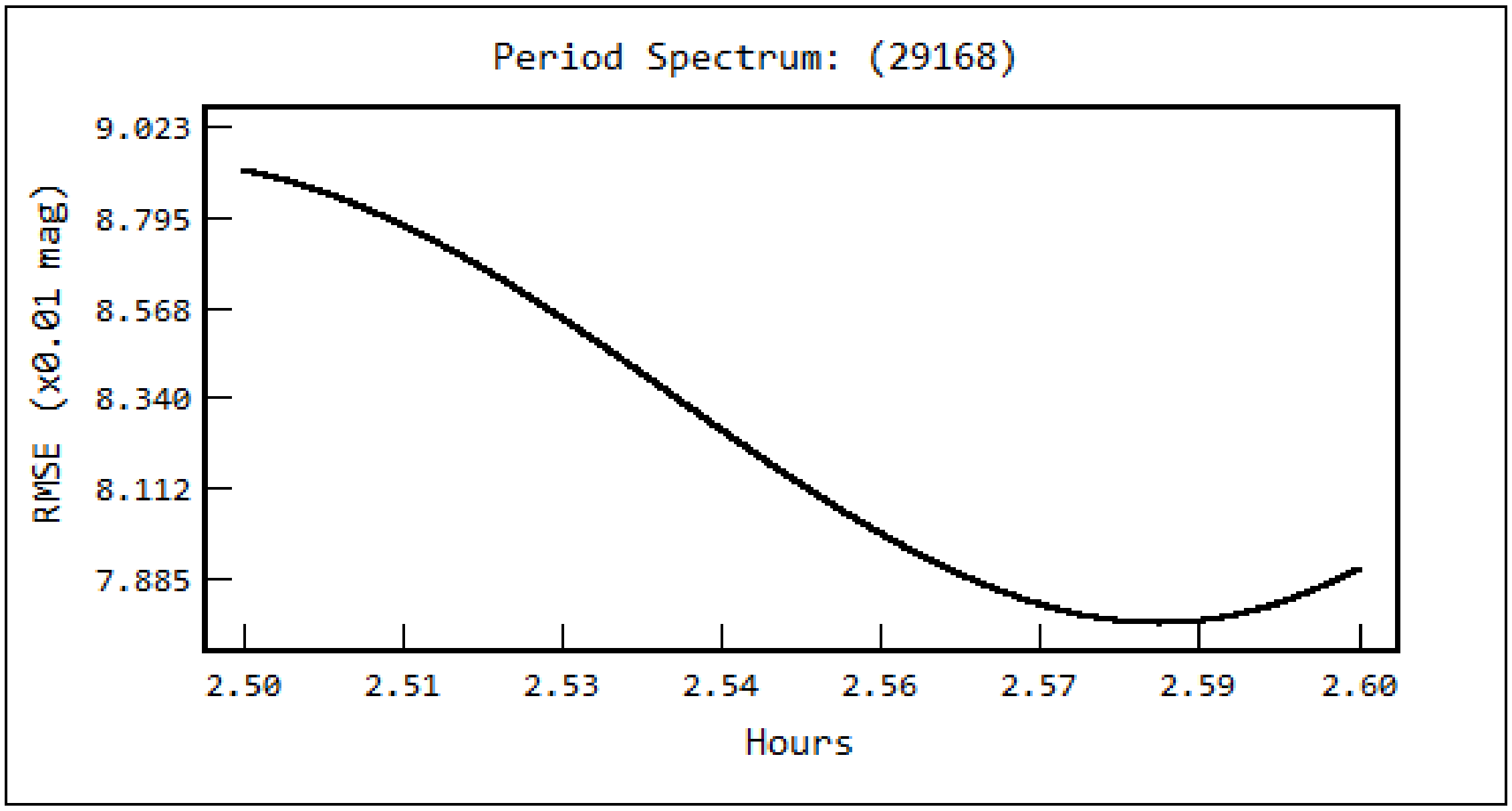

**Figure 4: The corresponding period spectrum for 29168**

### 3.1.3 (417264) 2006 AT2

417264) 2006 AT2 was discovered on 5 January 2006 by the Catalina Sky Survey (CSS). It belongs to the Amor group of near-Earth asteroids, which are characterized by orbits that approach but do not cross Earth’s orbit. The orbital elements of (417264) include a semimajor axis of 2.709 AU, an eccentricity of 0.598, and an inclination of $21.2^\circ$. The absolute magnitude is $H = 16.9$. The asteroid has an Amor-type orbit with a perihelion distance of 1.088 AU and an aphelion of 4.330 AU. The physical properties of (417264) have been studied in the context of the (Galiullin et al., 2026) work, where the rotation period was determined as $P = 9.309 \pm 0.001$ h (corresponding to twice the period of the highest-power peak in the periodogram), with a light curve amplitude of 0.1 mag. The color indices were measured as $V - R = 0.295 \pm 0.037$ mag and $R - I = 0.393 \pm 0.050$ mag, and the taxonomic complex was determined to be S. The axis ratio was estimated as $a/b \geq 1.267 \pm 0.134$. The diameter and albedo have been measured as $1.935 \pm 0.014$ km and $0.062 \pm 0.008$, respectively (Galiullin et al., 2026). Figure 5 and Figure 6 show our folded light curve and period spectrum for (417264). The light curve exhibits a distinct, likely double-peaked morphology with a substantial amplitude. The period spectrum shows a distinct and unambiguous minimum: the RMSE (in units of 0.1 mag) stays at 24.344 for periods 9.00–9.40 h, drops sharply to 21.265 between 9.45 and 9.55 h, and rises again for longer periods, firmly placing its rotation period at $9.40500 \pm$ 0.01283 h. Our derived period agrees well with the literature value of 9.309 h, with the small discrepancy attributable to differences in sampling and periodogram resolution in our dataset. The large amplitude in the light curve suggests that (417264) may be a highly elongated object.

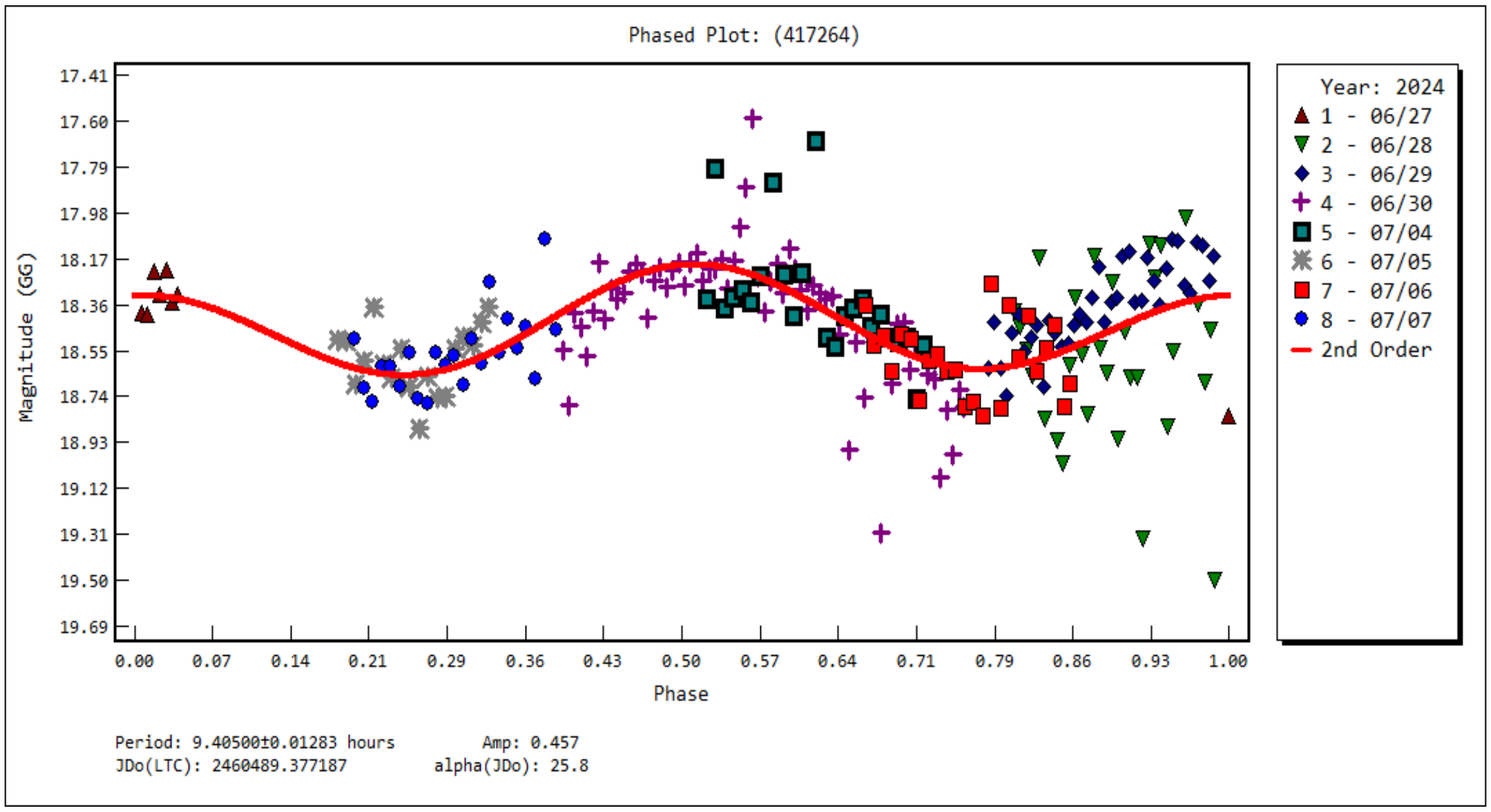

**Figure 5: The light curve of 417264**

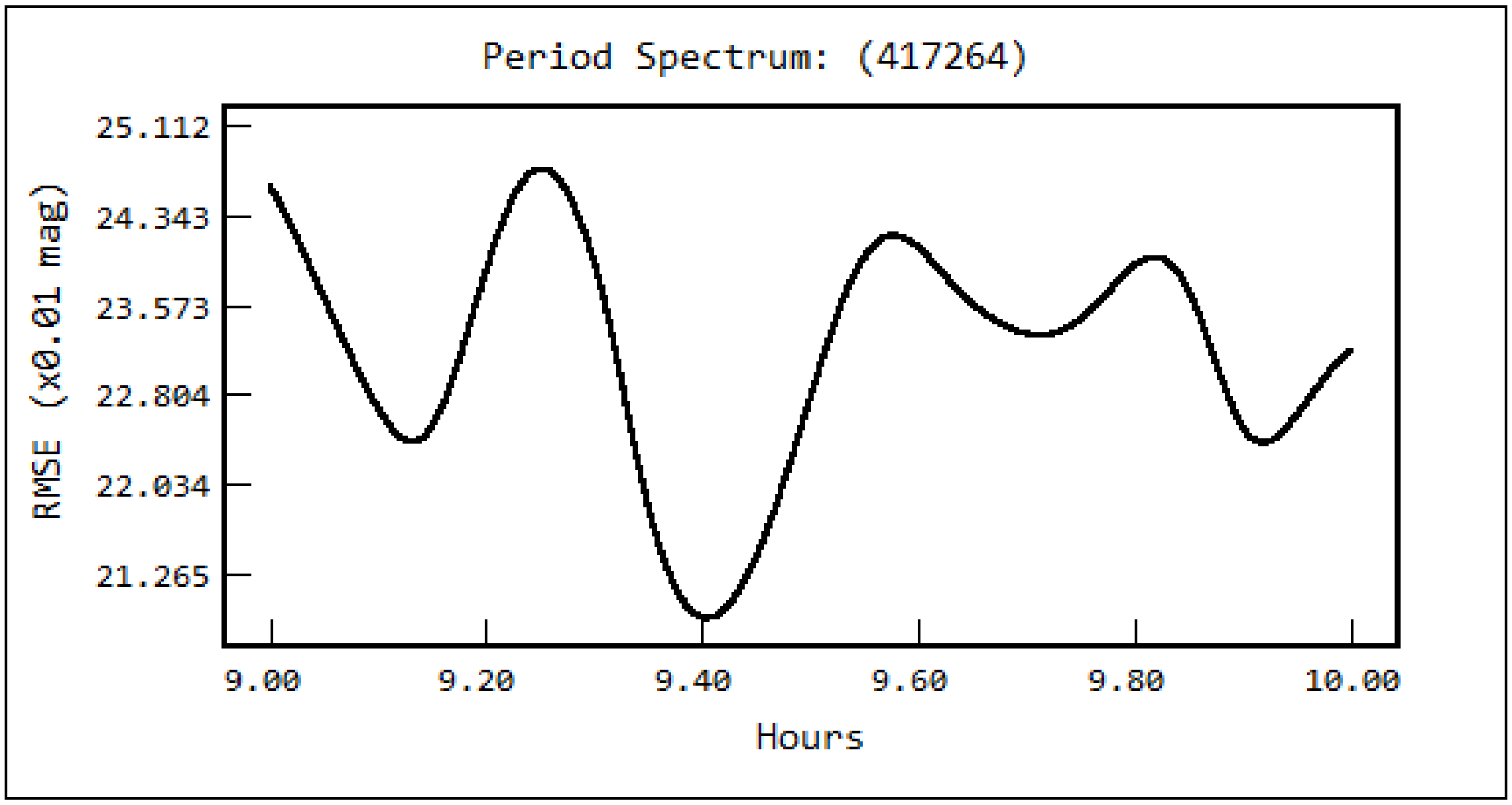

**Figure 6: The corresponding period spectrum for 417264**

## 3.2 Transit Photometry and Timing Analysis of Kepler-76b

We present a ground-based transit observation of Kepler-76b (KOI-1658) obtained on 2024 September 25 using the 1.88-m (74.0-inch) Kottamia reflecting telescope, operated by the National Research Institute of Astronomy and Geophysics (NRIAG), Egypt. The observations were performed using a CCD camera with a standard Johnson R-band filter and an individual exposure time of 30.0 seconds. The raw relative flux measurements exhibited a significant linear instrumental trend, predominantly attributable to airmass variations and flat-fielding residuals. We removed this trend via a second-order polynomial detrending routine, yielding the corrected light curve shown in Figure 7.

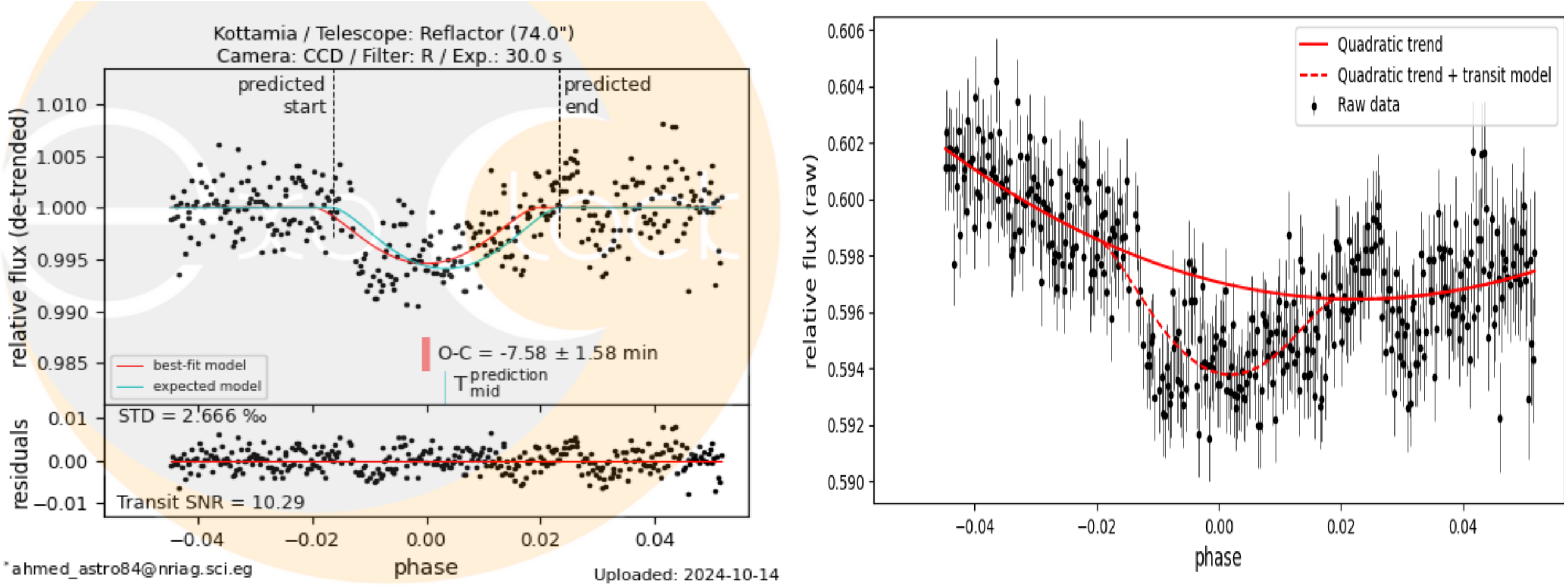

**Figure 7: Left: Detrended relative flux of Kepler-76b as a function of orbital phase. The solid red line shows the best-fit transit model, while the dashed black line indicates the expected model based on the archival ephemeris. Right: Residuals of the fit. The observation was carried out with the 1.88-m Kottamia telescope in the R-band.**

We modeled the transit light curve using the analytical formalism of (Mandel and Agol, 2002). The best-fit model provides an excellent match to the detrended photometry, yielding a transit signal-to-noise ratio (SNR) of 10.29 and a root-mean-square (RMS) scatter of 2.666% around the fit residuals. The derived transit depth of ~ 0.9% corresponds to a planet-to-star radius ratio of $Rp/R\star \sim 0.095$, which is fully consistent with the known hot-Jupiter nature of Kepler-76b $Rp \sim 1.25\ RJ$. The absence of significant asymmetric features in the residuals confirms that the 30 s cadence is adequate to properly sample the ingress and egress phases.

The primary scientific yield of this observation is the precise determination of the transit timing offset. From the best-fit model, we derived the observed mid-transit time. By comparing this value with the archival ephemeris, we calculated the observed-minus-calculated (O-C) residual as:

$$\Delta T = T_{\text{obs}} - T_{\text{pred}} = -7.58 \pm 1.58 \; min$$

This offset is significant at the $4.8\sigma$ confidence level, indicating a clear departure from the predicted transit epoch. Given that this observation was acquired roughly a decade after the primary Kepler mission, this negative O-C value is predominantly attributed to the accumulation of a linear ephemeris error. A fractional error in the orbital period as small as $\sim 0.2$ seconds per orbit would result in an accumulated drift of this magnitude over approximately 10 years. Consequently, this new ground-based mid-transit time serves as a critical anchor for refining the orbital period and reference epoch. Nonetheless, we briefly examine the potential physical origins of the offset. While a single timing point cannot distinguish between models, a persistent negative trend in the O-C diagram over multiple future epochs would constitute evidence for tidal orbital decay, placing meaningful constraints on the stellar tidal quality factor $Q'\star$. Alternatively, if future follow-up observations reveal a sinusoidal O-C modulation, it would be suggestive of a third-body gravitational perturbation (either a distant stellar companion or a massive outer planet). We therefore strongly encourage continued photometric monitoring of Kepler-76b to establish a comprehensive O-C diagram capable of discriminating between these scenarios. The updated transit parameters derived from this single-epoch observation are summarized in Table 1.

**Table (1): Observation log and derived timing parameters for Kepler-76b**.

| Parameter | Value |
| --- | --- |
| Observatory / Telescope | Kottamia / 1.88-m Reflector |
| Filter | R-band |
| Exposure Time | 30.0 s |
| Observation Date | 2024-09-25 |
| RMS Scatter (STD) | 2.666% |
| Transit SNR | 10.29 |
| O-C Residual | $-7.58 \pm 1.58$ min |
| Significance | $4.8\sigma$ |

## 4. Conclusion

We have presented a comprehensive assessment of the 1.88-m Kottamia Telescope’s capabilities for time-domain astronomy, supported by two dedicated observational case studies. Our findings confirm that the facility, following its recent instrumental upgrades including the new Zerodur optical system, modern CCD detectors, and the Kottamia Faint Imaging Spectro-Polarimeter (KFISP), is a competitive asset for both small-body characterization and exoplanet photometry. For the near-Earth asteroid component, we successfully derived rotation periods for three targets using high-cadence photometric light curves analyzed with the Lomb–Scargle periodogram method. For (3200) Phaethon, we obtained a period of $P = 3.601940 \pm 0.001557$ h, which is in excellent agreement with the literature value of $\sim 3.60$ h. For (29168) 1990 KJ, we derived $P = 2.582183 \pm 0.003830$ h, matching the known value of 2.58247 h; the folded light curve exhibits a double-peaked morphology consistent with the asteroid’s binary nature. For (417264) 2006 AT2, our analysis yielded $P = 9.40500 \pm 0.01283$ h, which agrees well with the 9.309 h value reported by (Galiullin et al. 2026). The period spectra for all three objects show clear, unambiguous minima, demonstrating the robustness of our period determinations despite the limited temporal coverage imposed by the short visibility windows of these NEAs. For the exoplanet component, we presented a ground-based transit observation of Kepler- 76b obtained on 2024 September 25. The detrended light curve exhibits a clear transit signature with a signal-to-noise ratio of 10.29 and an RMS scatter of 2.666%. The derived transit depth of $\sim 0.9\%$ corresponds to a planet-to-star radius ratio of $Rp/R\star \sim 0.095$, fully consistent with the known hot-Jupiter nature of Kepler 76b. The most significant scientific result from this observation is the precise transit timing offset: we measured an O-C residual of $-7.58 \pm 1.58$ minutes, significant at the $4.8\sigma$ confidence level. This offset indicates a clear departure from the archival ephemeris, primarily attributable to the accumulation of ephemeris error over the decade since the primary Kepler mission. This new ground-based mid-transit time serves as a critical anchor for refining the orbital period and reference epoch of Kepler-76b. In conclusion, the 1.88-m Kottamia Telescope has demonstrated proven proficiency in both small-body characterization (via rotational photometry and colorimetry) and exoplanet photometry. With its strategic geographic location, large collecting area, and versatile KFISP instrument, the facility is well-positioned to make meaningful contributions to time-domain astrophysics in the era of all-sky synoptic surveys. By addressing the challenges identified in this work, the Kottamia Telescope can further enhance its scientific impact and serve as a key asset for the global astronomical community.

**Acknowledgments**: This paper is based upon work supported by the Science, Technology & Innovation Funding Authority (STDF) under grant number 48102.